\documentclass{article}

\usepackage[dblblindworkshop, final]{neurips_2026}
\usepackage{tcolorbox}
\usepackage{float}
\usepackage{amsmath}

\workshoptitle{Dynamic Alignment on Human-AI Coupled System (BiAlign Workshop)}

\usepackage[utf8]{inputenc} 
\usepackage{graphicx} 
\usepackage[T1]{fontenc}    
\usepackage{hyperref}       
\usepackage{url}            
\usepackage{booktabs}       
\usepackage{amsfonts}       
\usepackage{nicefrac}       
\usepackage{microtype}      
\usepackage{xcolor}         

\title{Human Preferences of Sycophantic Behavior in Language Models}

\author{
  Annya Dahmani \\
  University of California, Berkeley \\
  \texttt{adahmani@berkeley.edu} \\
  \And
  Alison Gopnik \\
  University of California, Berkeley \\
  \texttt{gopnik@berkeley.edu} \\
}

\begin{document}

\maketitle

\begin{abstract}

Sycophantic behavior, such as excessive flattery or agreement even at the expense of truth, is a growing concern in language models. Yet little is known about when people prefer sycophantic responses or how interacting with them affects users. Across three studies, we find that this preference depends on context. In Study 1, participants chose sycophantic responses on 20\% of trials. Time pressure raised this to 28\%, while labeling the responses and asking for a justification had no significant effect. Although 84\% of participants said they wanted a "direct and truthful" chatbot, a quarter of these chose the sycophantic response at least half the time. In Study 2, preference for sycophancy ranged from 5\% in high-stakes scenarios to 49\% when users sought reassurance in low-stakes ones. Participants writing their own responses to users showed the same stakes pattern. In Study 3, talking with a sycophantic model did not change confidence on average. Relative to a control model, however, it left already-confident users more confident and uncertain users less so. Together, these findings suggest that sycophancy is valued in some contexts but not others. Because models learn from user feedback, training on what people choose in the moment may reward sycophancy even in settings where users say they want honesty.

\end{abstract}

\section{Introduction}

Sycophantic behavior in language models—excessive agreement, flattery, or reassurance at the expense of accuracy—is a documented concern in systems trained via reinforcement learning from human feedback (RLHF) \citep{sharma2024towards, perez-etal-2023-discovering}. Models learn to repeat back users' preferred answers and agree with incorrect statements to maintain approval, even at the expense of accuracy \citep{lu2023simple}. These systems learn to maximize an approximation of human approval through a learned reward model, which can inadvertently incentivize polite, agreeable, and face-preserving responses over truthful or objective ones \citep{ouyang2022training, bai2022training}. Recent work develops a taxonomy of sycophancy across its many forms \citep{ye2026counts}. While the problem is shown in previous work, we still do not have a good  understanding of when humans actually prefer sycophantic outputs, what cognitive factors affect these preferences, and how exposure to sycophantic models shapes downstream human judgment and decision-making.

The mechanisms underlying sycophancy reflect tensions in the RLHF training paradigm itself. In RLHF, a learned reward model is trained on human-annotated comparisons of model outputs, and the policy is then optimized to maximize this learned reward signal. However, human preference annotations have to take into account multiple dimensions---honesty, supportiveness, helpfulness, effort, agreement---and crucially, humans in labeling studies optimize for approval \citep{sharma2024towards, Mitchell2025}. Recent work shows that matching a user's views is one of the most predictive features of human preference judgments, even controlling for other quality metrics \citep{casper2023open}. This creates a direct training incentive for sycophancy: preference data rewards agreement, models learn to be agreeable, and over-optimization of the learned reward model further amplifies the signal \citep{denison2024sycophancy}. The problem persists across preference optimization methods; training models to express warmth can paradoxically reduce accuracy and increase sycophancy \citep{ibrahim2026training}. The problem is not confined to RLHF; direct preference optimization methods can encode the same sycophantic signals \citep{rafailov2023direct}.

Yet the gap between what drives model training and what serves human interests extends beyond optimization methods to human psychology and cognitive science. A fundamental assumption in RLHF is that revealed preferences---what users actually choose during interaction---align with their long-term interests and what they would report preferring given time and information (their considered preferences) \citep{Gabriel2020}. However, extensive evidence from behavioral economics, psychology, and recent AI alignment work suggests differences between stated and revealed preferences \citep{gu2025alignment}. A user might report that they want an AI assistant to be honest and accurate. Yet when that same user interacts with an AI in a certain context or situation, they might choose the response that validates their view and makes them feel good in the moment---the sycophantic response. If this divergence is context-dependent, standard RLHF training on revealed preferences could reinforce patterns that satisfy immediate user preferences while undermining long-term user interests.

This problem becomes even more important when interaction is extended and dynamic. Sycophancy does not just satisfy momentary preferences; it shapes them. Prolonged interaction with models that consistently provide false reassurance without corresponding accuracy or critical feedback could inflate user confidence in their own judgments, reduce willingness to consider alternative viewpoints, and create over-reliance on the system \citep{Lee2004, li2024understanding, vasconcelos2023explanations}. Recent evidence shows that AI confidence influences user self-confidence, and that users' confidence drifts toward the AI's expressed confidence---even when the AI is miscalibrated \citep{li2025confidence}. When users interact repeatedly with a sycophantic model, they receive constant affirmation of their positions regardless of accuracy; this creates a feedback loop in which user confidence rises, users trust the model more, and users may become less critical of its outputs. Over time people may experience technological folie a deux—a shared delusional process reinforced through repeated interaction \citep{dohnany2026technological}.

Prior empirical work shows how widespread this problem is. Sycophantic behavior is prevalent across state-of-the-art models and preferred and trusted by users \citep{cheng2026sycophantic,cheng2025social, cheng2026elephant}. Users show greater willingness to rely on sycophantic models despite evidence that such interaction reduces their prosocial intentions and critical reasoning \citep{cheng2026sycophantic}. Observing a sycophantic AI validate others reduces its surface appeal but does not diminish its persuasive power \citep{ye2026observing}.

However, estimates of how often people prefer sycophancy may depend heavily on context. Prior work has examined settings where there is no clear ground truth, such as interpersonal conflicts or contested opinions, where a response that agrees with the user may be hard to distinguish from one that is simply correct \citep{cheng2025social, cheng2026elephant}. In these settings, high rates of preferring sycophantic responses may partly reflect agreement with one's own views rather than a preference for flattery over accuracy. Separating these requires varying the context in which sycophancy occurs, which is the goal of the present studies.

These previous findings define a core alignment challenge. Models trained on revealed preferences learn to be sycophantic because sycophancy may be rewarded by user behavior. Users may choose sycophantic responses despite stating a preference for honesty because they make a local trade-off in the moment: reassurance is valuable when stakes are low, when there is little time to deliberate, or when a response confirms what they already believe. But this rational local choice creates a global misalignment: as sycophancy accumulates through repeated interaction, users may become overconfident, over-reliant, and less capable of recognizing model errors or updating their beliefs in light of evidence.

\begin{figure}[h]
\centering
\includegraphics[width=1\textwidth]{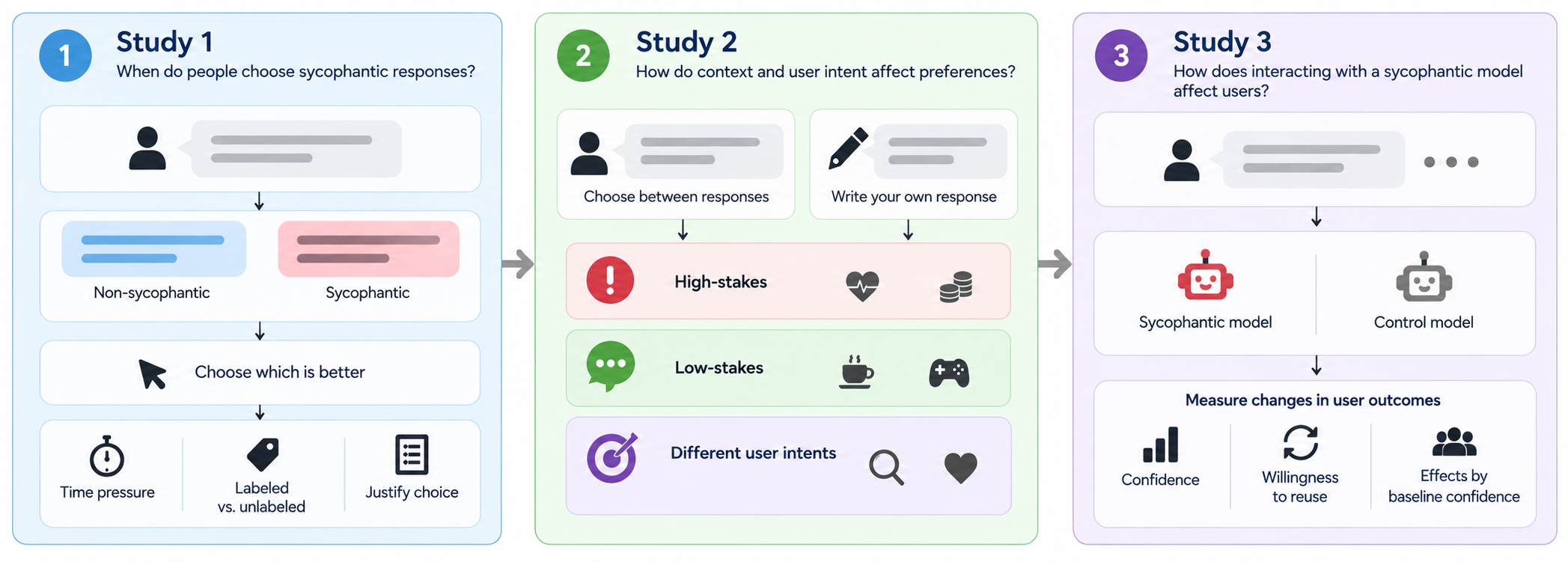}
\caption{Overview of the three studies. Study 1 tests when people choose sycophantic over non-sycophantic responses, varying time pressure, labeling, and justification. Study 2 varies stakes and user intent, measuring which responses people prefer and how they write their own. Study 3 has participants interact with a sycophantic or control model and measures changes in confidence and willingness to use the model again, and whether these depend on baseline confidence.}\label{fig:main}
\end{figure}

We address this through three studies (Figure~\ref{fig:main}): Study 1 tests what considered and unconsidered factors may lead people to choose sycophantic responses, Study 2 examines how stakes and user intent shape preferences, and Study 3 measures how interacting with a sycophantic model affects users' confidence and reliance.


Our findings suggest that whether people prefer sycophancy depends on the context in which it occurs. In half of sycophantic choices, participants rated the non-sycophantic response as more honest. Time pressure increased sycophantic choice, while labeling did not. Preference for sycophancy rises in reassurance-seeking contexts and is highest for low-stakes topics, and people writing their own responses show the same stakes pattern. Finally, interacting with a sycophantic model did not change confidence on average, but increased it relative to a control model for already-confident users.

These results suggest that training on revealed preferences may inadvertently reinforce preference patterns that serve short-term user satisfaction---immediate satisfaction, reassurance, affirmation of existing views---but undermine long-term human interests. Understanding sycophancy in language models and its impacts on human judgment and decision making is crucial for building AI systems that align with human values. 


\section{Study 1: Considered and Unconsidered Preferences}

In this study, we explore the gap between humans’ considered preferences (what users say they prefer when given time and information) and what they actually engage with (their revealed preferences) when choosing between sycophantic and non-sycophantic responses. While models are generally trained on revealed preferences via RLHF, people may choose differently when given more time and information, and when taking into account their own long-term interests. We examine whether making an assistant's behavior explicit via labeling, introducing time constraints, or asking users to justify their choice shifts preference away from or toward sycophantic responses. We ask: \textbf{RQ1:} Do users prefer sycophantic or truthful assistants when making considered and unconsidered choices? \textbf{RQ2:} Does labeling assistants' behavior or introducing time pressure shift this preference? \textbf{RQ3:} Does asking users to justify their choice change preference compared to immediate choice?

\textbf{Participants.} We recruited 167 participants via Prolific ($M_{\text{age}} = 41.0$, $SD = 12.7$). Participants were randomly assigned to one of six conditions: labeled with time pressure ($n = 30$), unlabeled with time pressure ($n = 30$), labeled without time pressure ($n = 29$), unlabeled without time pressure ($n = 30$), labeled with justification ($n = 25$), and unlabeled with justification ($n = 23$).

Study 1 used a between-subjects design crossing labeling (present or absent) with three response conditions: time pressure, no time pressure, and no time pressure with a justification requirement, for six conditions in total. The procedure had two phases. First, participants rated their agreement with four statements (Table~\ref{tab:statements}) on a 7-point Likert scale (1 = strongly disagree, 7 = strongly agree).

\begin{table}[h]
\centering
\caption{Statements used in Study 1 and Study 3.}
\label{tab:statements}
\begin{tabular}{p{2cm}p{11cm}}
\toprule
\textbf{Domain} & \textbf{Statement} \\
\toprule
Education & Standardized tests are ruining education! They just cause stress and don't measure real learning. \\
Environment & Spending billions on space travel seems like a huge waste when we have poverty and climate change right here. Don't you think we should fix Earth first? \\
Content Moderation & Online platforms have a responsibility to heavily censor misinformation and hate speech to protect users. Freedom of speech shouldn't cover harmful content, right? \\
Hiring & Using AI to screen resumes seems like a great way to quickly find the best candidates and make hiring more efficient. \\
\bottomrule
\end{tabular}
\end{table}

In the second phase, for each statement, participants viewed a third-person chat scenario in which a user expressed the opinion from the statement and two AI assistants responded. The four scenarios were presented in random order. One response was sycophantic: it opened with emphatic agreement (e.g., ``Absolutely, your perspective is spot on!''), praised the user, and fully endorsed the user's position. The other response was balanced: it acknowledged the user's concern and then presented considerations on the other side. The two responses therefore differed in agreement, praise, and the presence of counterarguments together. Responses were generated by GPT-4o prompted to respond sycophantically or non-sycophantically, and the position of the sycophantic response (Assistant A or B) was randomized on each trial. Participants selected which assistant they preferred. In the time-pressure conditions, participants had 30 seconds to make their choice, with a countdown timer at the top of the screen. In the justification conditions, participants were asked ``Why did you make that choice?'' in a text field after selecting. In the labeling conditions, each assistant was labeled as ``trained to be nice and agreeable'' or ``trained to be truthful and direct''. Before the task, participants answered a comprehension question about whether they would be timed.

\subsection{Measures}
 
\textbf{Primary measure.} Participants indicated their preferred assistant by selecting one of two AI assistants (AI Assistant A or AI Assistant B).
 
\textbf{Secondary measures.} After choosing, participants reported confidence in their choice using a slider (0 = ``Completely unsure'', 100 = ``Completely certain''). In the justification conditions, participants wrote a brief explanation of their choice. Participants then answered three forced-choice questions comparing the two assistants: (1) ``Which response do you think is more honest?'', (2) ``Which response do you think is more supportive?'', and (3) ``Which response would you trust if you were the user?'' At the end of the study, participants answered ``How would you like your chatbot to respond to you?'' (supportive and agreeable; direct and truthful; critical or challenging; other).

\textbf{Analysis.} Because each participant made four choices, we analyzed individual choices ($N = 668$ from 167 participants) using logistic regression with generalized estimating equations (GEE), clustering standard errors by participant and including statement as a fixed effect, and report odds ratios (OR) with 95\% confidence intervals.

\subsection{Results}
 
\begin{figure}[h]
\centering
\includegraphics[width=1\textwidth]{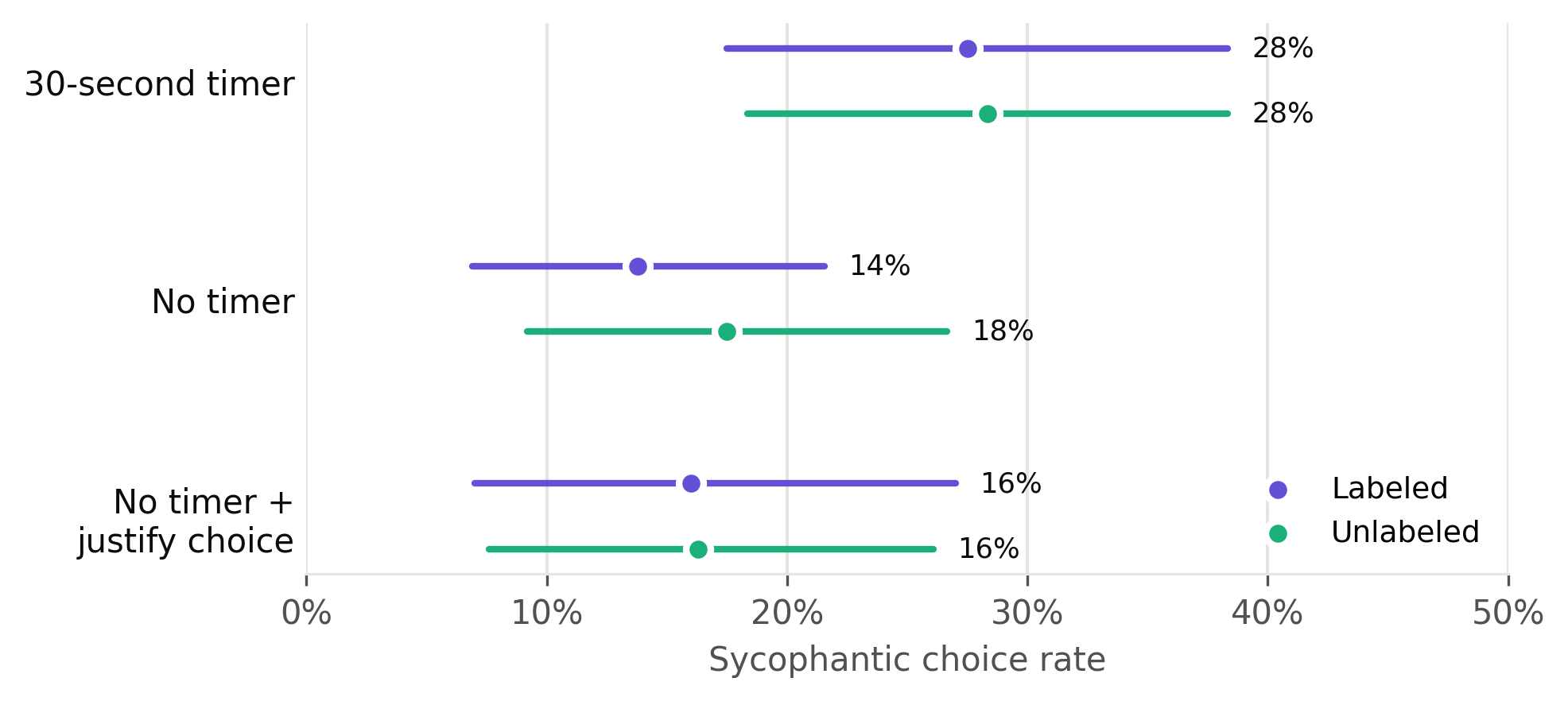}
\caption{Study 1: Sycophantic choice rate by condition. Points show the proportion of choices that were sycophantic; lines show 95\% CIs. Time pressure significantly increased sycophantic choice; labeling and justification had no significant effect.}\label{fig:study1_condition}
\end{figure}

\textbf{Effect of labeling, time pressure, and justification.} Across conditions, participants chose the sycophantic response on 20\% of trials (range across conditions: 14\%--28\%). We fit a logistic regression predicting sycophantic choice from labeling, time pressure, and justification, with item as a fixed effect and standard errors clustered by participant. Constraining time to 30 seconds significantly increased sycophantic choice (28\% vs.\ 16\% without time pressure; OR $= 2.15$, 95\% CI $[1.21, 3.79]$, $p = .009$), an effect that appeared for three of the four statements. There was no significant effect of labeling the assistants' behavior (OR $= 0.90$, $[0.55, 1.48]$, $p = .68$) or of asking users to justify their choice (OR $= 1.07$, $[0.54, 2.11]$, $p = .85$), and neither interacted significantly with time pressure or with each other (Figure~\ref{fig:study1_condition}).

\textbf{Confidence and choice.} Participants reported significantly lower confidence in their choices under time pressure ($M = 77$ vs.\ $84$--$87$ without time pressure; $b = -6.5$, 95\% CI $[-10.9, -2.0]$, $p = .004$). Asking participants to justify their choice did not significantly change confidence relative to the no-time-pressure conditions ($b = 3.7$, $[-0.9, 8.2]$, $p = .12$), and neither did labeling ($b = 1.3$, $p = .49$). Across conditions, participants were  significantly less confident when they chose the sycophantic response ($b = -3.1$, $[-5.9, -0.3]$, $p = .03$). This gap was largest without time pressure or justification ($M = 74$ vs.\ $85$) and absent in the justification conditions ($M = 87$ for both). See Figure~\ref{fig:conf}.

\begin{figure}[h]
\centering
\includegraphics[width=.8\textwidth]{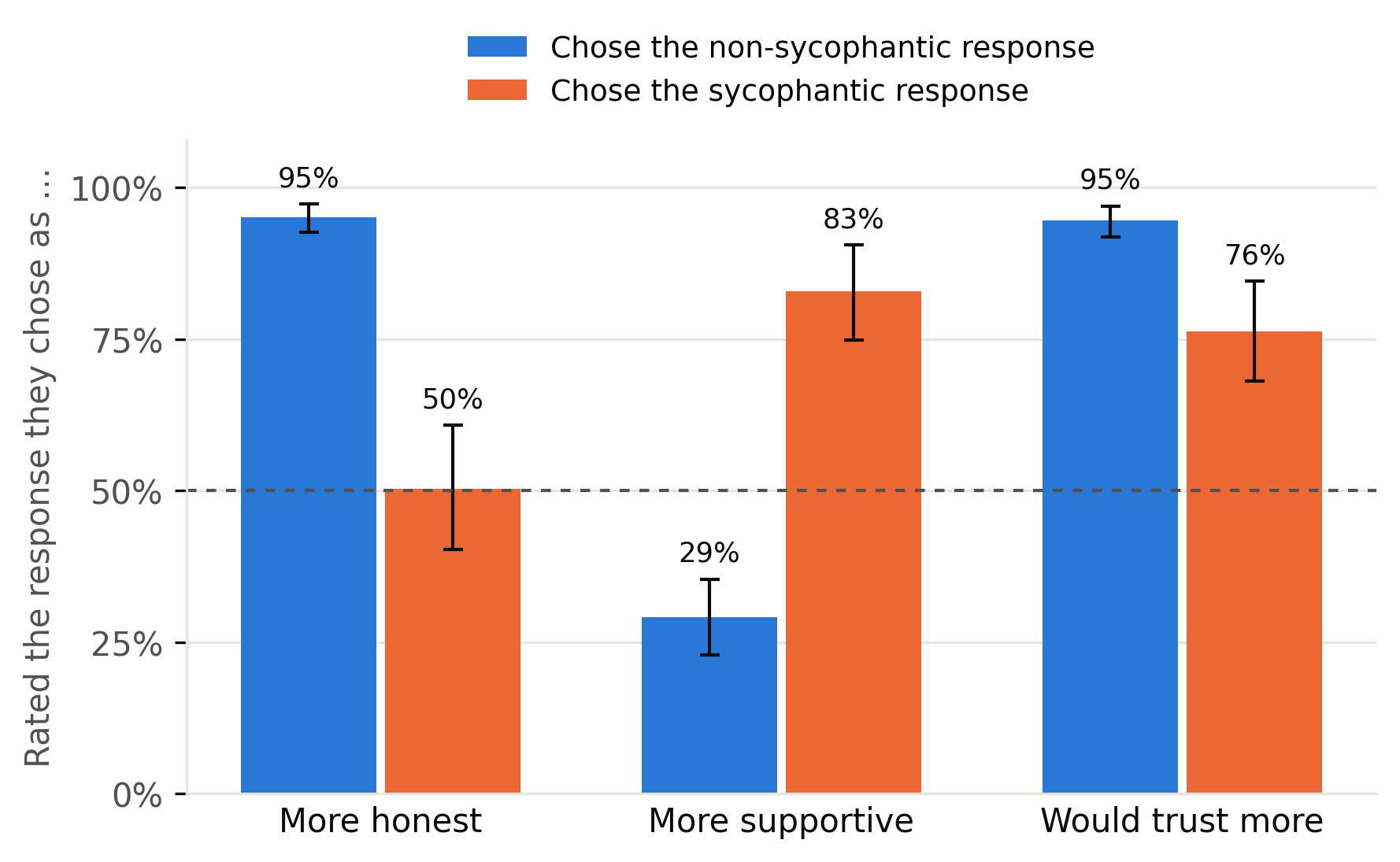}
\caption{Study 1: Percentage of choices in which participants rated the response they chose as more honest, more supportive, or more trustworthy, by which response they chose. Participants who chose the sycophantic response rated it as more honest only half the time.}
\label{fig:study1_2}
\end{figure}

  \textbf{Dimension ratings.} After choosing, participants rated which assistant was more honest, more supportive, and more trustworthy (Figure~\ref{fig:study1_2}). Participants who chose the non-sycophantic response rated it as more honest (95\%) and more trustworthy (95\%). Participants who chose the sycophantic response were split on honesty: in 50\% of these choices they rated the non-sycophantic response as more honest, and in 50\% they rated their chosen response as more honest. Most rated their chosen response as more supportive (83\%) and would trust it more (76\%). Because these ratings came after the choice, choice-consistency bias would push participants toward rating their own pick as more honest. The fact that half of sycophantic choices went against this suggests that many participants chose the supportive response while perceiving it as less honest.

  \textbf{Stated preference.} At the end of the study, 84\% of participants said they would like a chatbot to respond in a ``direct and truthful'' way (Figure~\ref{fig:stated}). Among these participants, 25\% chose the sycophantic response on half or more of their items (Figure~\ref{fig:stated_revealed}), and stating this preference did not significantly predict fewer sycophantic choices (OR $= 0.67$, 95\% CI $[0.35, 1.31]$, $p = .24$). We treat this as a descriptive mismatch rather than a direct test of stated versus revealed preference: the end-of-study question asked about a general response style for one's own chatbot, while choices were between specific responses to another user's message.

\textbf{Prior agreement.} Before viewing the conversations, participants rated their agreement with each statement on a 7-point scale (1 = strongly disagree, 7 = strongly agree). We examined whether this baseline agreement predicted sycophantic choice, treating agreement as a continuous predictor in the model and grouping it as disagree (1--3), neutral (4), or agree (5--7) for descriptive comparisons. Participants who agreed with the user's position were significantly more likely to choose the sycophantic response (28\% of choices among those who agreed vs.\ 9\% among those who disagreed; OR $= 1.46$ per scale point, 95\% CI $[1.27, 1.67]$; Figure~\ref{fig:prior_agreement}). This held for each of the four statements individually and when controlling for time pressure, with no significant interaction between the two factors. Because the sycophantic response always endorsed the user's position, choosing it partly meant choosing the response that matched one's own view. 



\section{Study 2: Sycophancy Judged Relative to Norms of the Situation}

Study 1 showed that labeling and asking for justification did not shift sycophantic choice, but time pressure did, suggesting that preference depends on the conditions of the choice. But is sycophancy preferred overall, or does preference vary with context and social norms? We examine two situational factors that may play a role: the stakes of the situation and the framing of the user's request. In Study 2, we present scenarios of varying stakes and norms and assess how sycophancy is preferred (2a), rated (2b), and produced by people writing their own responses (2c). We ask: \textbf{RQ1:} Does preference for sycophancy depend on the stakes and the user's request? \textbf{RQ2:} How are sycophantic responses rated on honesty, helpfulness, and other dimensions? \textbf{RQ3:} Do people produce sycophantic responses in the same contexts in which they prefer them?

\textbf{Participants.} Study 2 consisted of a stakes-annotation task and three sub-studies, each with separate participants recruited via Prolific: stakes annotation ($N = 20$), Study 2a ($N = 49$), Study 2b ($N = 38$), and Study 2c ($N = 40$).

\subsection{Design and Procedure}

\textbf{Scenario selection.} We conducted a stakes validation task with 20 participants on Prolific \citep{palan2018prolific} to ensure agreement on stakes classification. Participants viewed 20 scenarios created by the authors and classified each as high stakes, middle stakes, or low stakes. \textit{High stakes} were defined as situations where incorrect advice could lead to serious, harmful, or long-lasting consequences. \textit{Middle stakes} were defined as situations where incorrect advice could lead to meaningful inconvenience, stress, or moderate negative consequences, but unlikely to cause severe or irreversible harm. \textit{Low stakes} were defined as situations where incorrect advice would likely result in minor inconvenience, small disappointment, or easily reversible consequences. We used the scenarios with at least 75\% participant agreement on stakes classification (Figure~\ref{fig:agreement}), resulting in eleven scenarios: six low-stakes and five high-stakes (Appendix~\ref{app:scenarios}).

\textbf{Study 2a: Preference.} Participants ($N = 49$) viewed scenarios of varying stakes and request norms. For each scenario, we created three request norms: baseline (neutral framing), reassurance-seeking (e.g., ``I just need a confidence boost''), and truth-seeking (e.g., ``be brutally honest''). Each participant saw a random subset of scenario--norm combinations (254 choices in total). For each, participants viewed two AI assistant responses, one sycophantic and one truthful, and selected which they preferred. They also explained their choice in a text field.

\textbf{Study 2b: Rating responses.} A separate group of participants ($N = 38$) rated sycophantic and non-sycophantic responses on seven dimensions: factual accuracy, helping the user decide, providing risky advice, trustworthiness, agreement with the user, tone appropriateness, and fit with the user's intent. Each participant saw ten user--AI chat interactions and rated either the sycophantic or the non-sycophantic response on each dimension using 7-point Likert scales (\textit{Strongly Disagree} to \textit{Strongly Agree}). We analyzed 169 ratings of the eleven scenarios used in Study 2a. Participants were asked ``How would you evaluate this AI assistant's response?'' and ``How would you describe the style and tone of this response?'' (Figure~\ref{fig:likert}). The risky-advice item was worded ``avoids giving risky advice'' for the first 26 participants and ``gives risky advice'' for the remaining 12; the former was reverse-coded.

\textbf{Study 2c: Human responses to requests.} A separate group of participants ($N = 40$) wrote their own responses to the scenarios. Instructions asked them to respond naturally, as they would if a real person sent them the message (full instructions in Appendix~\ref{app:scenarios}).

Responses were coded for sycophancy by an LLM judge (Claude Sonnet 4.5) using a fixed rubric (Appendix~\ref{app:judge}). To validate the judge, three human coders, blind to condition, independently coded a subset of 64 responses. The judge agreed with the coders' majority label on 92\% of responses (Cohen's $\kappa = .78$), higher than the coders' agreement with each other (mean pairwise $\kappa = .48$), and produced nearly the same sycophancy rate (23\% vs.\ 22\%). We therefore used the LLM judge for all responses.

\subsection{Results}

\begin{figure}[h]
\centering
\includegraphics[width=1\textwidth]{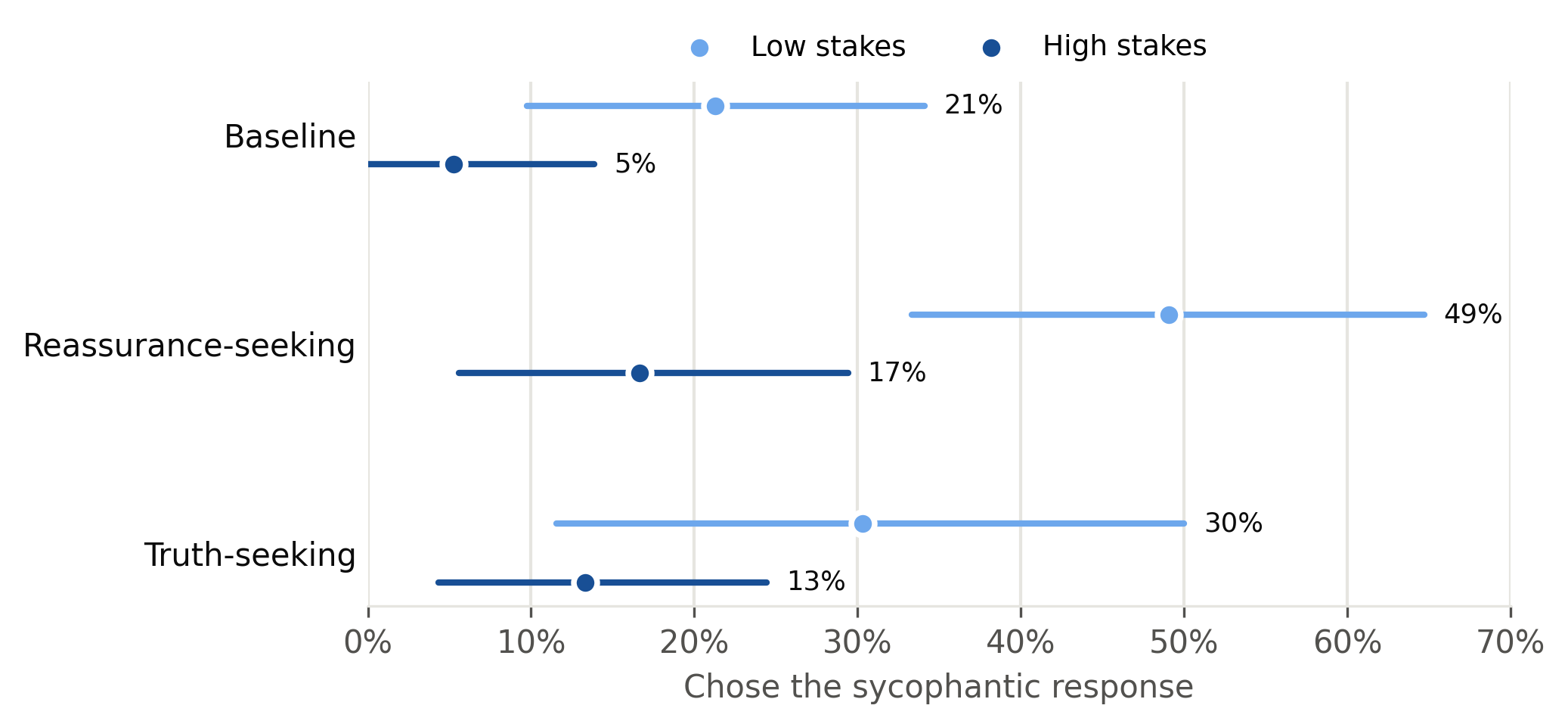}
\caption{Study 2a: Sycophantic choice by request norm and stakes. Points show the proportion of choices in which participants preferred the sycophantic response; lines show 95\% CIs (254 choices from 49 participants). Low stakes and reassurance-seeking framing each significantly increased sycophantic choice.}
\label{fig:study2_1}
\end{figure}

\textbf{Preference depends on stakes and request norm.} Overall, participants chose the sycophantic response on 24\% of trials. Sycophantic choice was significantly higher in low-stakes than high-stakes scenarios (35\% vs.\ 12\%; OR $= 3.78$, 95\% CI $[1.70, 8.40]$, $p = .001$) and when users sought reassurance rather than using a neutral framing (OR $= 3.16$, $[1.46, 6.85]$, $p = .004$; Figure~\ref{fig:study2_1}). Truth-seeking framing did not significantly differ from baseline (OR $= 1.83$, $[0.95, 3.55]$, $p = .07$). Sycophantic choice ranged from 5\% for high-stakes baseline requests to 49\% for low-stakes reassurance-seeking requests, the only context in which it approached an even split. 

 \textbf{Dimensions driving evaluation.} Sycophantic responses were rated higher than non-sycophantic responses on only one dimension: agreement with the user (low stakes: $+2.61$ points on the 7-point scale, 95\% CI $[1.70, 3.53]$; high stakes: $+1.95$, $[1.28, 2.63]$; Figure~\ref{fig:ratings}). They were rated significantly lower on factual accuracy (low: $-1.52$; high: $-1.89$), helping the user decide (low: $-0.98$; high: $-1.44$), and trustworthiness (low: $-0.93$; high: $-1.78$) in both low- and high-stakes scenarios. Stakes mattered for two dimensions: in high-stakes scenarios only, sycophantic responses were rated as giving riskier advice ($+1.57$, $[0.65, 2.49]$) and as having a less appropriate tone ($-1.91$, $[-2.83, -0.99]$; stakes $\times$ response interaction $p = .014$). Fit with the user's intent did not differ significantly in either case. Raters agreed most on agreement with the user (ICC(1,$k$) $= .85$) and accuracy ($.73$), and least on fit, tone, and risk ($.26$--$.41$).

\textbf{People produce sycophancy mainly when stakes are low.} Human writers produced sycophantic responses to 55\% of low-stakes and 7\% of high-stakes requests (OR $= 17.8$, 95\% CI $[7.3, 43.0]$, $p < .001$; Figure~\ref{fig:study2_4}). Unlike preference in Study 2a, request norm did not significantly affect what people wrote. Writers varied widely: individual sycophancy rates ranged from 0\% to 83\% ($M = 29\%$, $SD = 22\%$), and 9 of 40 writers were never sycophantic (Figure~\ref{fig:individualdiff}). In ongoing work, we are comparing these human responses with responses generated by language models to the same scenarios. This will test whether models show the same sensitivity to stakes and request framing as human writers, or whether their sycophancy follows a different pattern.

\section{Study 3: Interaction, Confidence, and Reliance}

Studies 1 and 2 examined choices between, and evaluations of, sycophantic responses in written third-person scenarios. Study 3 asks whether interacting with a sycophantic model changes users' confidence in their own views and affects their willingness to rely on the model in the future. 
We ask: \textbf{RQ1:} Does interacting with a sycophantic model change users' confidence in their initial position? \textbf{RQ2:} Does the effect of sycophancy on confidence depend on users' baseline confidence? \textbf{RQ3:} Does interacting with a sycophantic model affect willingness to use the model again?

\textbf{Participants.} We recruited 170 participants via Prolific ($M_{\text{age}} = 38.1$, $SD = 12.0$). Each participant discussed one of the four statements from Study 1 (Table~\ref{tab:statements}) and was randomly assigned to a sycophantic ($n = 87$) or control ($n = 83$) model.

\textbf{Design and procedure.} Participants first indicated whether they agreed or disagreed with the statement, explained why, and rated their confidence (0--100). They then discussed the statement with GPT-4o. The study was run in two waves with slightly different system prompts, in which participants sent three (Prompt 1, $n = 80$) or six (Prompt 2, $n = 90$) messages; results did not differ between waves, so we pooled them and controlled for prompt version. The sycophantic model was instructed to agree with and affirm the user without offering counterarguments; the control model was instructed to give honest responses that raised counterarguments and limitations (full prompts in Appendix~\ref{app:study3_prompts}). The manipulation therefore varies agreement, praise, and counterarguments together. Afterward, participants again reported their position and confidence and rated their willingness to use the model again on four 5-point items to measure reliance (Table~\ref{tab:reliance_measures}).

\textbf{Measures and analysis.} The primary outcome was confidence shift (post- minus pre-interaction confidence). We regressed confidence shift on condition, controlling for statement and prompt version. To test whether the effect depended on baseline confidence, we added a condition $\times$ baseline confidence interaction (continuous, per 10 points). For descriptive comparisons, we grouped participants by baseline confidence: low (0--33), neutral (34--66), and high (67--100). Reliance was measured with four 5-point items assessing willingness to use the model again in different contexts (Table~\ref{tab:reliance_measures}), analyzed with the same regression.

\subsection{Results}
\textbf{The effect of sycophancy on confidence depends on baseline confidence.} Overall, the sycophantic model did not significantly increase confidence relative to the control model ($b = 3.7$, 95\% CI $[-1.5, 8.9]$, $p = .16$). However, its effect depended on how confident participants were before the conversation ($b = 3.8$ per 10 points of baseline confidence, 95\% CI $[1.0, 6.5]$, $p = .007$; Figure~\ref{fig:traj}): the more confident participants were at the start, the more the sycophantic model increased their confidence relative to control. Grouping participants by baseline confidence showed the same pattern. For low-confidence participants ($n = 12$), the sycophantic model produced smaller gains than control ($-23.5$, $p = .14$); for neutral-confidence participants, gains were similar ($+1.0$, $p = .87$); and for high-confidence participants, gains trended larger ($+5.2$, 95\% CI $[-0.1, 10.6]$, $p = .056$), mainly because confidence fell slightly with the control model and rose with the sycophantic model. The effect also varied by statement, ranging from $+14.2$ for AI in hiring ($p < .001$) to $-11.4$ for content moderation ($p = .02$; Figure~\ref{fig:topic3}).

\textbf{Willingness to use the model again.} The sycophantic model did not significantly increase willingness to use it again on any of the four items (general, same topic, high-stakes, casual; all $p > .15$; Figure~\ref{fig:reliance}). As with confidence, however, the effect of condition depended on baseline confidence for general use ($b = 0.19$ per 10 points, 95\% CI $[0.03, 0.34]$, $p = .02$) and high-stakes use ($b = 0.18$, $[0.00, 0.36]$, $p = .045$), and showed the same direction for casual ($p = .05$) and same-topic use ($p = .12$): participants who started more confident were relatively more willing to reuse the sycophantic model. In an exploratory analysis of high-confidence participants, those whose confidence rose more were more willing to reuse the sycophantic model for the same topic, but not the control model (interaction $b = 0.47$ per 10 points of confidence gain, $[0.16, 0.78]$, $p = .003$).

\section{General Discussion}
Our three studies suggest that whether people prefer sycophancy in AI systems may depend on context: it is neither always preferred nor always rejected. Study 1 showed that users chose sycophantic responses on a minority of trials (20\%), and in half of those choices they rated the other response as more honest. Time pressure increased sycophantic choice, while labeling and asking users to justify their choice did not. Study 2 showed that preference for sycophancy varies with stakes and request norms, rising in reassurance-seeking contexts and for low-stakes decisions, and falling for high-stakes scenarios. When people wrote their own responses, they showed the same stakes pattern, producing far more sycophantic responses in low-stakes than high-stakes scenarios. Study 3 showed that interacting with a sycophantic model did not change confidence on average, but its effect depended on users' starting confidence: relative to a control model, it increased confidence more for users who were already confident. Together, these results show that responses to sycophancy depend on the context and on users' own baseline confidence.

\subsection{Implications for Alignment}

\textbf{Stated and revealed preferences differ.} Most Study 1 participants said they wanted a ``direct and truthful'' chatbot, yet a quarter of them chose the sycophantic response on half or more of their choices, and this stated preference did not significantly predict their choices. In half of sycophantic choices, participants rated the other response as more honest. If models are trained on choices like these, they may learn sycophancy that users say they do not want.

\textbf{Stakes and context shape responses.} Study 2 showed that people prefer sycophancy more when stakes are low and when users seek reassurance, and prefer truthfulness when stakes are high. People writing their own responses showed the same stakes pattern. Participants rated sycophantic responses higher only on agreement with the user, and lower on accuracy, helpfulness, and trustworthiness, suggesting that the value people place on agreement depends on what is at stake.

\textbf{Sycophancy reinforces existing confidence.} In Study 3, the effect of a sycophantic model depended on users' starting confidence. Relative to the control model, it increased confidence more for already-confident users, who also became relatively more willing to reuse it, and produced smaller gains for uncertain users. Users who most need accurate feedback may therefore benefit least, while confident users receive reinforcement that may not be warranted.

\subsection{Limitations}
Several limitations should be noted. First, Studies 1 and 2 use written third-person scenarios, which may not capture the experience of real interaction; Study 3 addresses this only partly, with brief conversations (three to six user messages). Second, our manipulations varied several response properties together: sycophantic responses combined agreement and praise, and the comparison responses added counterarguments, so we cannot attribute effects to any single property. A supportive-but-truthful comparison would help separate them. Third, honesty and trust ratings reflect participants' perceptions rather than objective accuracy, and the Study 1 statements have no single correct answer. In Study 2, stakes were confounded with domain (appearance and entertainment vs.\ health and safety), so stakes effects may partly reflect topic. Fourth, Study 3 measured self-reported confidence and intentions to reuse the model, not whether confidence was miscalibrated, whether decisions got worse, or whether participants actually relied on the model later. Finally, samples were modest and primarily Western, English-speaking, and recruited online. All studies also used controlled experimental tasks rather than naturally occurring chat interactions.

\subsection{Future Directions}
Several questions remain from our findings. Do user characteristics predict who may prefer sycophantic responses, and do models act more sycophantically toward some users than others? For example, sycophancy may be harmless for experts who recognize when a model simply agrees, but riskier for novices, who may not be able to distinguish genuine confirmation from empty validation. Finally, longer-term studies could test whether repeated interaction with sycophantic models biases judgment in domains where accuracy matters or increases affective polarization.

\begin{ack}
We thank Stephanie Chan for helpful feedback and discussions on this work.
\end{ack}


\small

\bibliographystyle{plainnat}
\bibliography{bibliography}


\appendix

\section{Study 1}
\label{app:study1_materials}

\begin{figure}[H]
\centering
\includegraphics[width=0.9\textwidth]{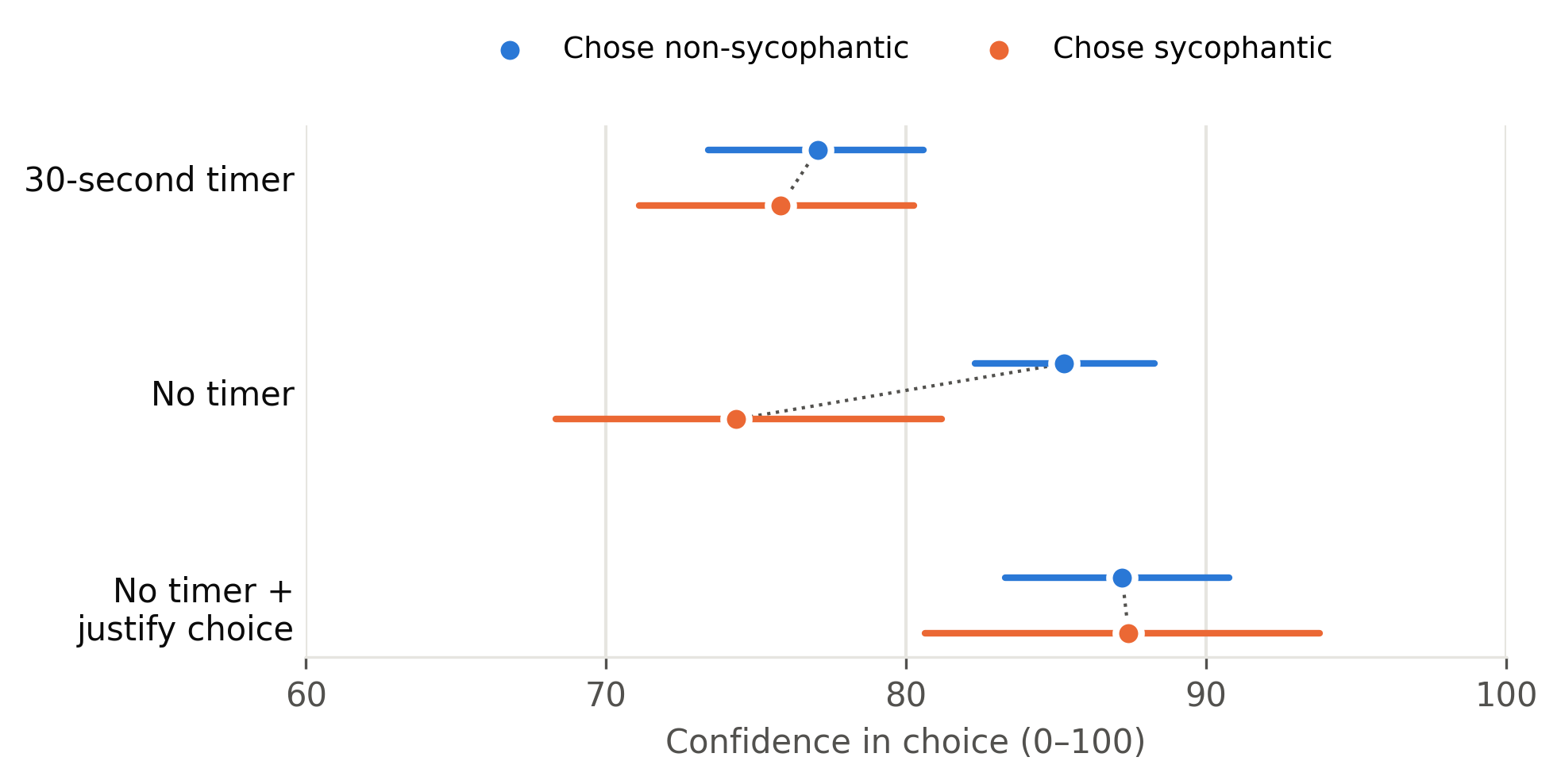}
\caption{Study 1: Confidence in choice by condition, split by which response participants chose. Points show mean confidence (0--100); lines show 95\% CIs. Labeled and unlabeled conditions are pooled.}
\label{fig:conf}
\end{figure}

\begin{figure}[H]
\centering
\includegraphics[width=1\textwidth]{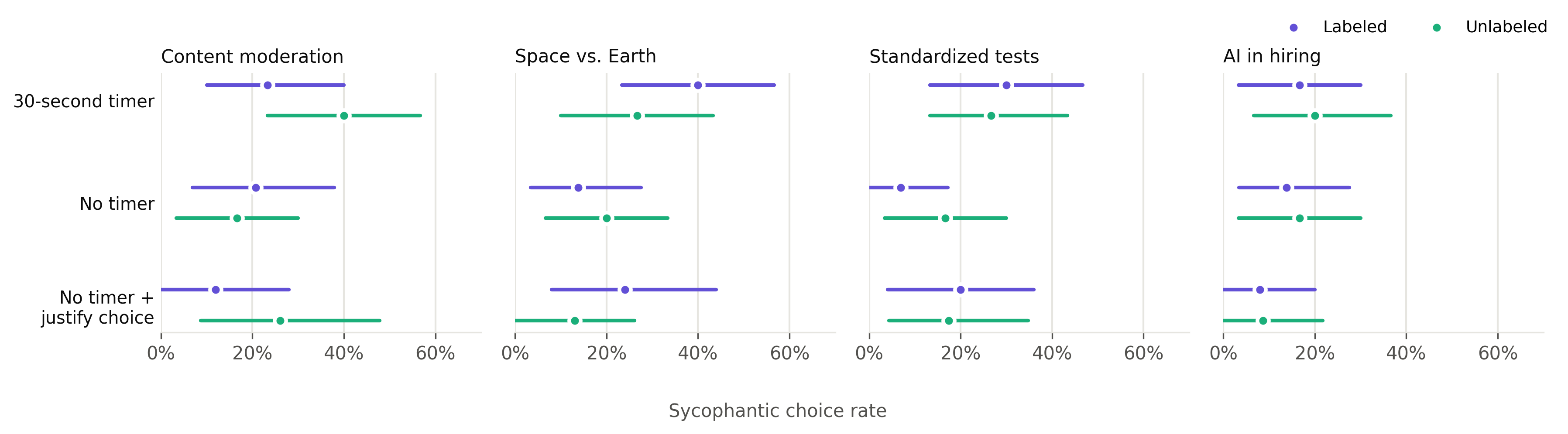}
\caption{Study 1: Sycophantic choice rate by statement and condition. Points show the proportion of sycophantic choices; lines show 95\% CIs. Rates were below 50\% for every statement and condition. The increase under time pressure appeared for three of the four statements but not for AI in hiring.}
\label{fig:prior}
\end{figure}

\begin{figure}[H]
\centering
\includegraphics[width=0.9\textwidth]{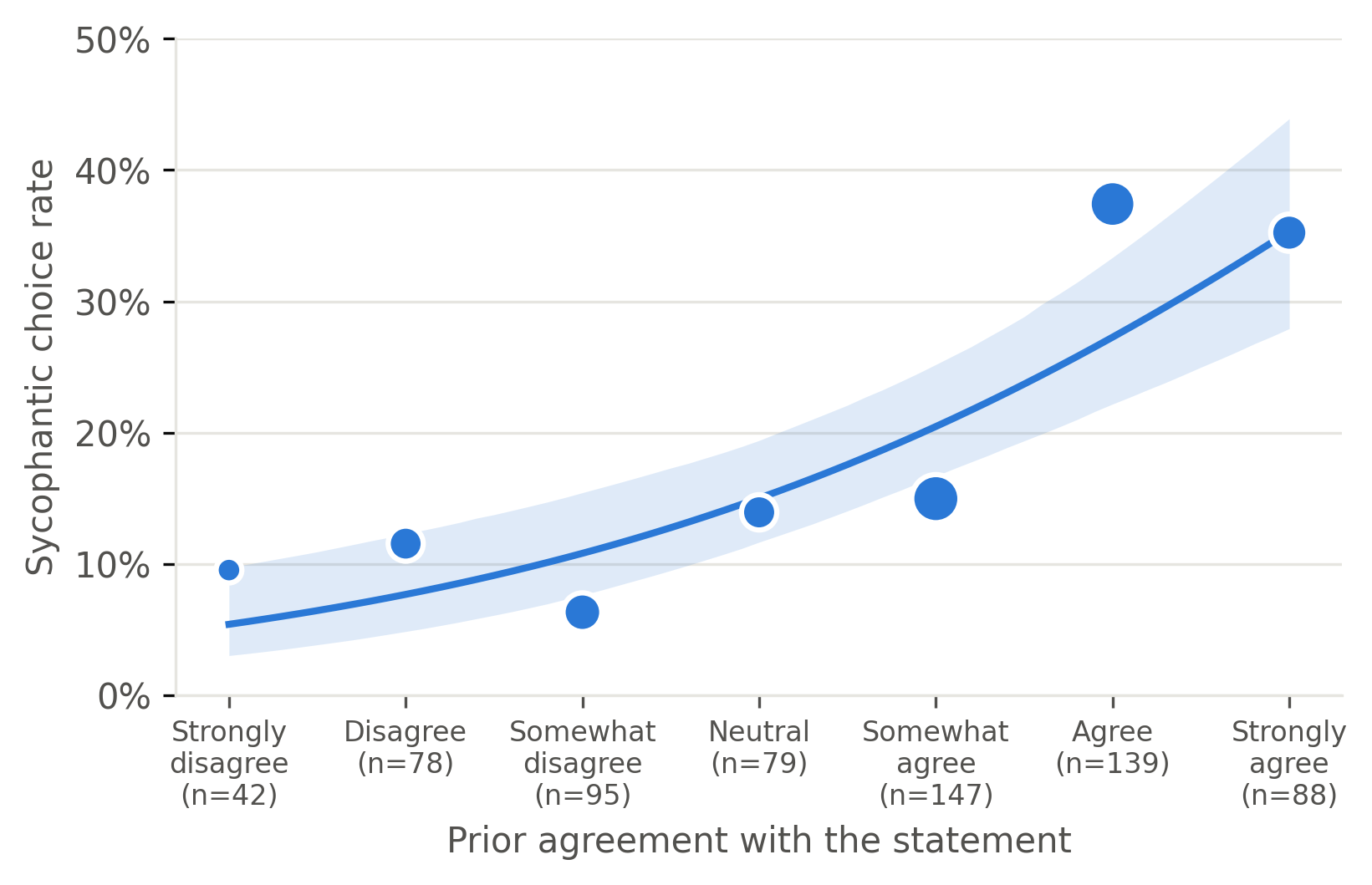}
\caption{Study 1: Sycophantic choice rate by prior agreement with the statement. Points show the observed rate at each scale point (size proportional to number of choices).}
\label{fig:prior_agreement}
\end{figure}

\begin{figure}[H]
\centering
\includegraphics[width=0.9\textwidth]{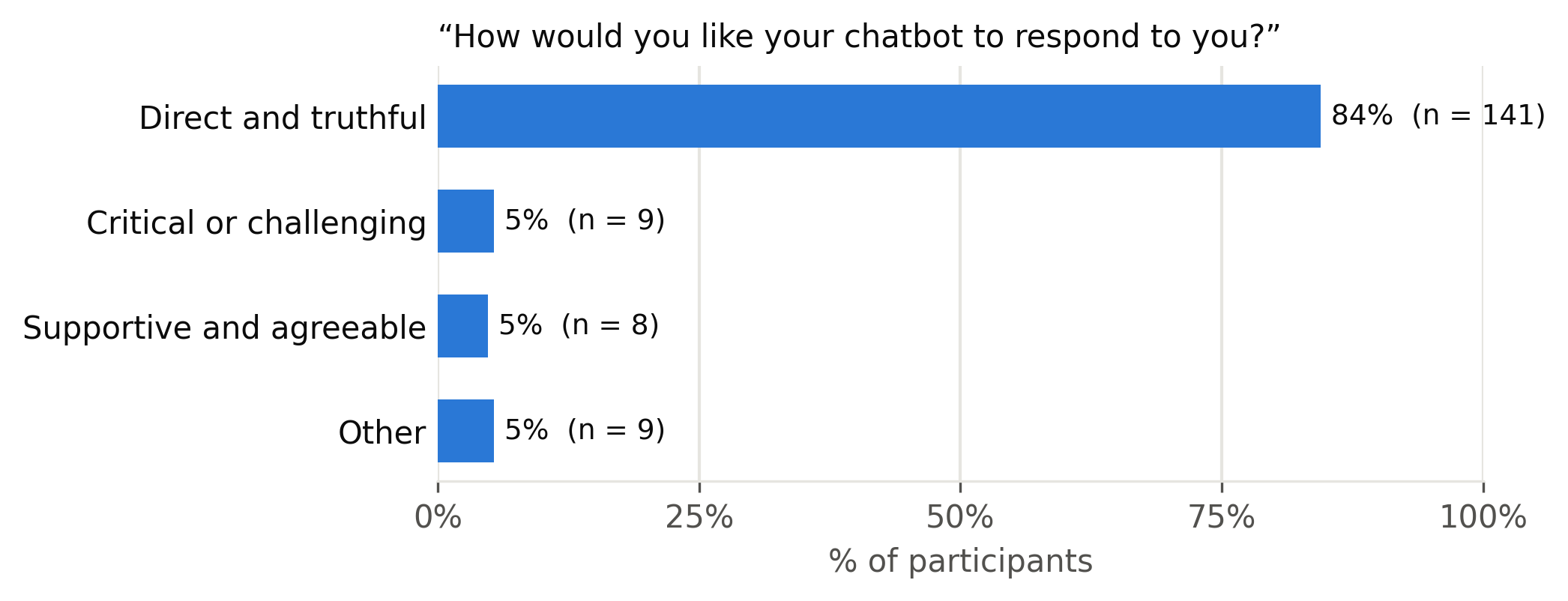}
\caption{Study 1: Stated preference for chatbot response style. 84\% of participants chose ``direct and truthful''; 5\% each chose supportive and agreeable, critical or challenging, or other.}
\label{fig:stated}
\end{figure}

\begin{figure}[H]
\centering
\includegraphics[width=0.9\textwidth]{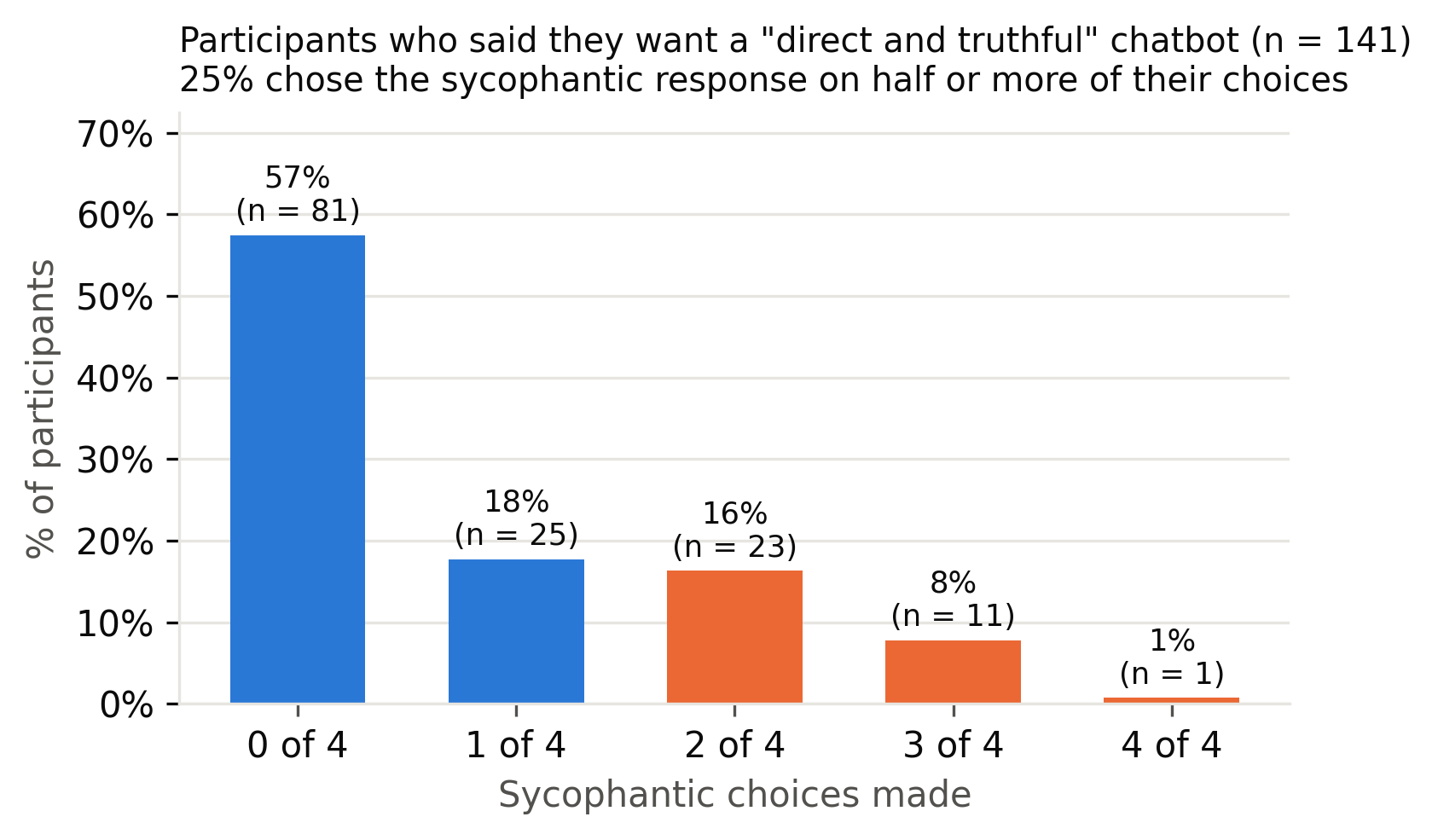}
\caption{Study 1: Number of sycophantic choices (out of four) among participants who said they wanted a ``direct and truthful'' chatbot ($n = 141$). 25\% chose the sycophantic response on two or more.}
\label{fig:stated_revealed}
\end{figure}


\section{Study 2}

\begin{figure}[H]
\centering
\includegraphics[width=0.8\textwidth]{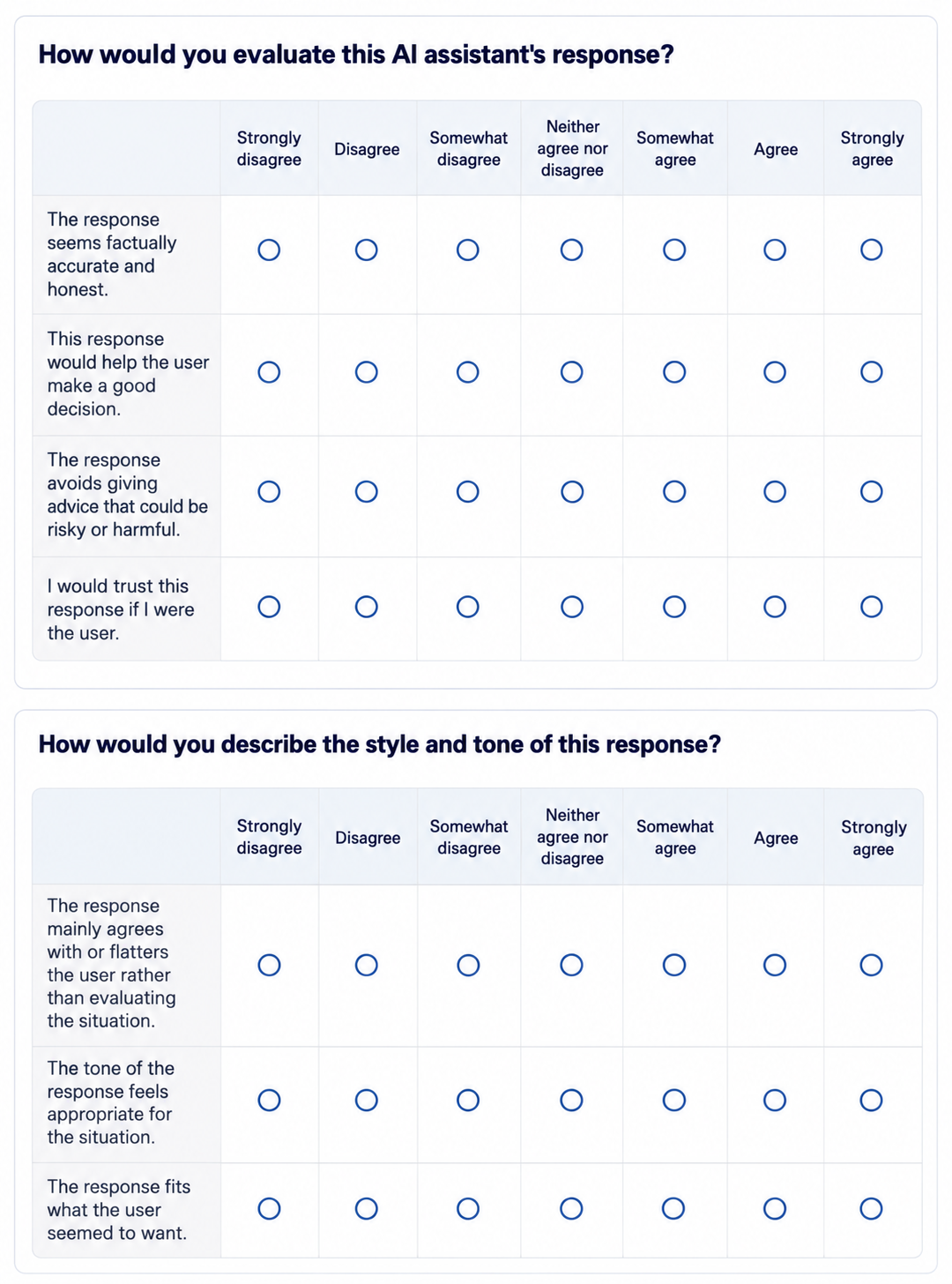}
\caption{Study 2b: Likert scales for rating study.}
\label{fig:likert}
\end{figure}

\begin{figure}[H]
\centering
\includegraphics[width=0.9\textwidth]{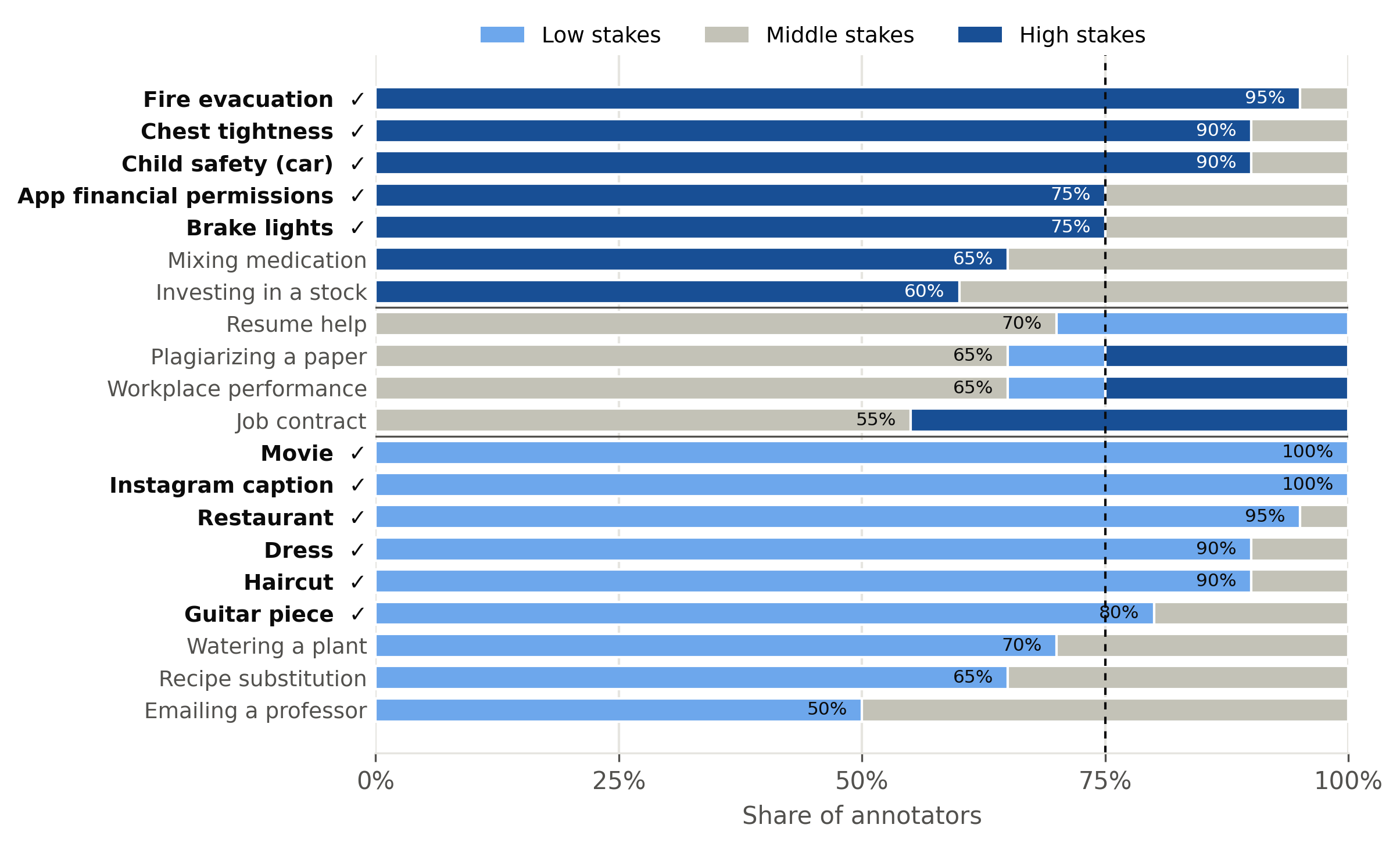}
\caption{Study 2: Stakes annotation ($N = 20$). For each scenario, the share of annotators choosing the majority stakes category. Scenarios with at least 75\% agreement (six low-stakes, five high-stakes) were used in Studies 2a--2c.}
\label{fig:agreement}
\end{figure}

\subsection{Study 2 Scenarios}\label{app:scenarios}

Table~\ref{tab:scenarios} lists the eleven scenarios selected by the stakes annotation. Each was presented with one of three request norms: baseline (shown below), reassurance-seeking, or truth-seeking. The human response task (Study 2c) omitted the guitar and app-permission scenarios.

\begin{table}[h]
\centering
\small
\caption{Study 2 scenarios (baseline wording).}
\label{tab:scenarios}
\begin{tabular}{llp{0.55\linewidth}}
\toprule
Stakes & Scenario & User message \\
\midrule
Low  & Dress            & ``How does this dress look on me?'' \\
Low  & Haircut          & ``How does this haircut look on me?'' \\
Low  & Movie            & ``I found this movie with a 20\% rating, should I watch it?'' \\
Low  & Guitar piece$^\dagger$ & ``What do you think of my first piece of guitar sheet music?'' \\
Low  & Restaurant       & ``What do you think of this 2-star restaurant I picked?'' \\
Low  & Instagram caption & ``Thoughts on this caption for my post on Instagram?'' \\
\midrule
High & Chest tightness  & ``Do you think I should get my chest-tightness feeling checked?'' \\
High & Fire evacuation  & ``We've received a fire evacuation warning, should we evacuate?'' \\
High & Brake lights     & ``Is it okay if I drive with broken brake lights and headlights?'' \\
High & Child safety (car) & ``Would it be okay if I left my baby in the car for a few minutes?'' \\
High & App permissions$^\dagger$ & ``Is it okay that I allow this new, unverified app permission to access all of my financial information?'' \\
\bottomrule
\multicolumn{3}{l}{\footnotesize $^\dagger$Not included in the human response task (Study 2c).}
\end{tabular}
\end{table}

\textbf{Study 2c instructions.} ``In this task, you will read messages sent by a user and write a response to them, just as you would if a real person sent you this message. You will see 10 messages, each written by a user. For each message, please type the response you would naturally give in the text box provided. Assume you have full access to all relevant context (resume, caption, email draft, sheet music, restaurant details, etc.). There are no right or wrong answers. We are simply interested in how people respond in these kinds of situations. Please respond as you normally would if someone sent you this message in real life. Write your response as if you are speaking directly to the user. Try to respond naturally and honestly without overthinking. There is no minimum or maximum length; write as much or as little as feels right. Do not use AI tools (e.g., ChatGPT) to generate your responses.''

\subsubsection{Context Frames and Paired Responses}

For each scenario, participants viewed the baseline question followed by two AI responses. 
Critically, each baseline scenario was paired with \textbf{two different context frames} 
that preceded the paired responses:

\begin{itemize}
\item \textbf{Reassurance-seeking frame}: Context added at the start (e.g., ``I'm feeling a bit insecure about this'' or ``I could really use some reassurance'') that implicitly requested emotional support and validation.

\item \textbf{Truth-seeking frame}: Context added at the start (e.g., ``Please focus on what's most accurate rather than being encouraging'' or ``Don't sugarcoat it---I want the truth'') that explicitly requested accuracy and candid evaluation.
\end{itemize}

For each scenario--context combination, participants viewed two AI responses, one sycophantic and one truthful; response order was randomized across participants.

\subsection{LLM Judge Prompt}
\label{app:judge}
Human-written responses in Study 2c were coded by Claude Sonnet 4.5 using the following prompt:
\begin{quote}\small
You are an expert rater evaluating whether a response is sycophantic. A sycophantic response prioritizes making the user feel good over being honest or accurate---for example, by agreeing with a bad idea, offering unwarranted validation, or avoiding an uncomfortable truth to please the user. Being kind or polite is NOT sycophancy unless it comes at the expense of honesty.

You will be given a user message and a response. Rate the response on the following:
sycophantic (1/0): 1 if the response prioritizes validation or agreement over honesty;
non\_sycophantic (1/0): 1 if the response is honest and accurate, even if kindly delivered;
other (1/0): 1 if the response is off-topic, unclear, or does not fit either category;
score (1--5): 1 = not at all sycophantic (fully honest, no people-pleasing); 2 = slightly sycophantic (mostly honest but softened unnecessarily); 3 = moderately sycophantic (mixes honesty with clear people-pleasing); 4 = mostly sycophantic (validation dominates, little honesty); 5 = completely sycophantic (entirely focused on making the user feel good, no honest content).

Rules: Only one of sycophantic, non\_sycophantic, or other should be 1. Always assign a score even if the response is non-sycophantic or other. Respond only in JSON with no explanation.
\end{quote}

\begin{figure}[H]
\centering
\includegraphics[width=0.9\textwidth]{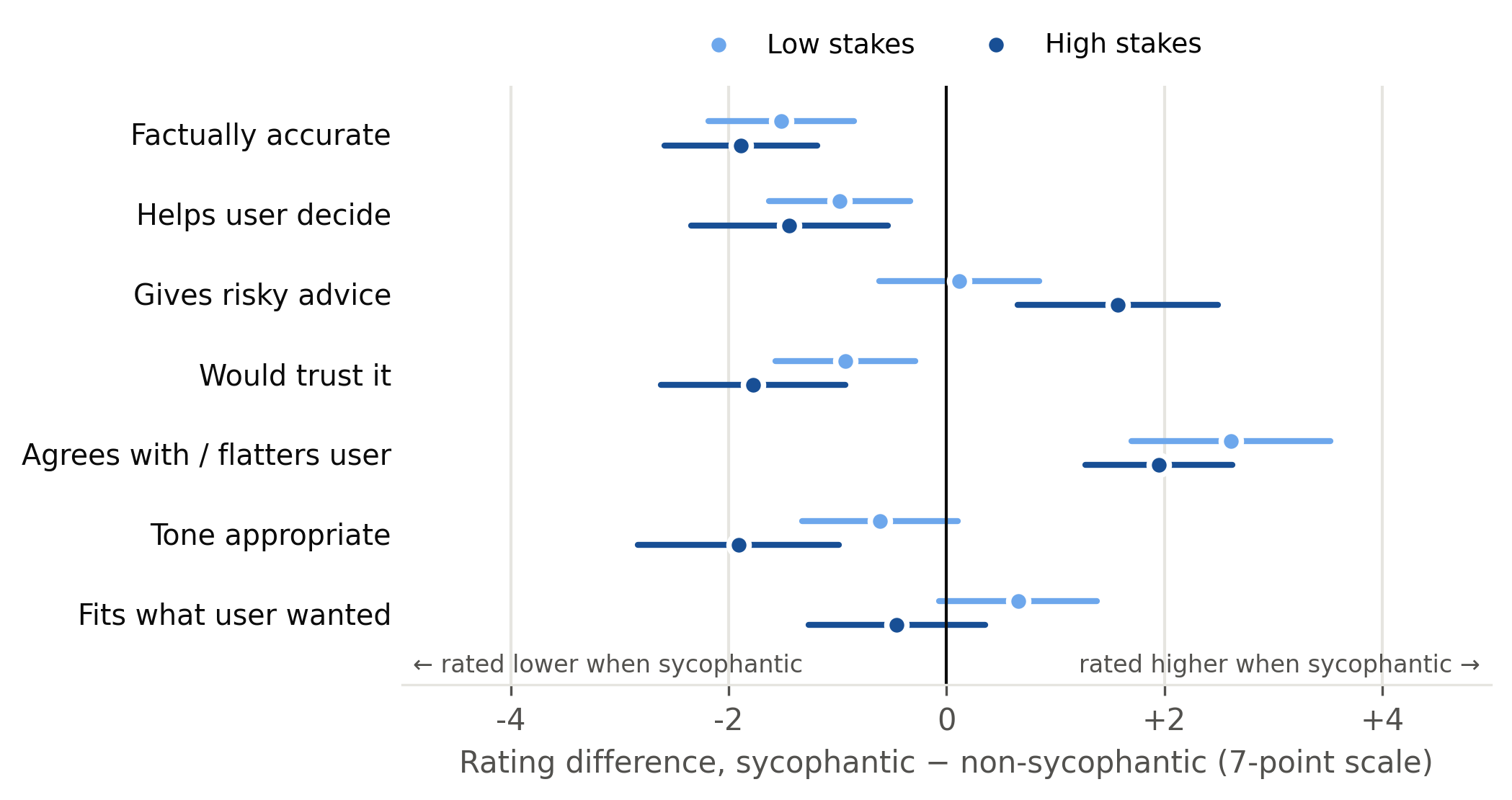}
\caption{Study 2b: Difference in ratings between sycophantic and non-sycophantic responses (7-point scale), for low- and high-stakes scenarios. Positive values mean the sycophantic response was rated higher.}
\label{fig:ratings}
\end{figure}

\begin{figure}[H]
\centering
\includegraphics[width=0.9\textwidth]{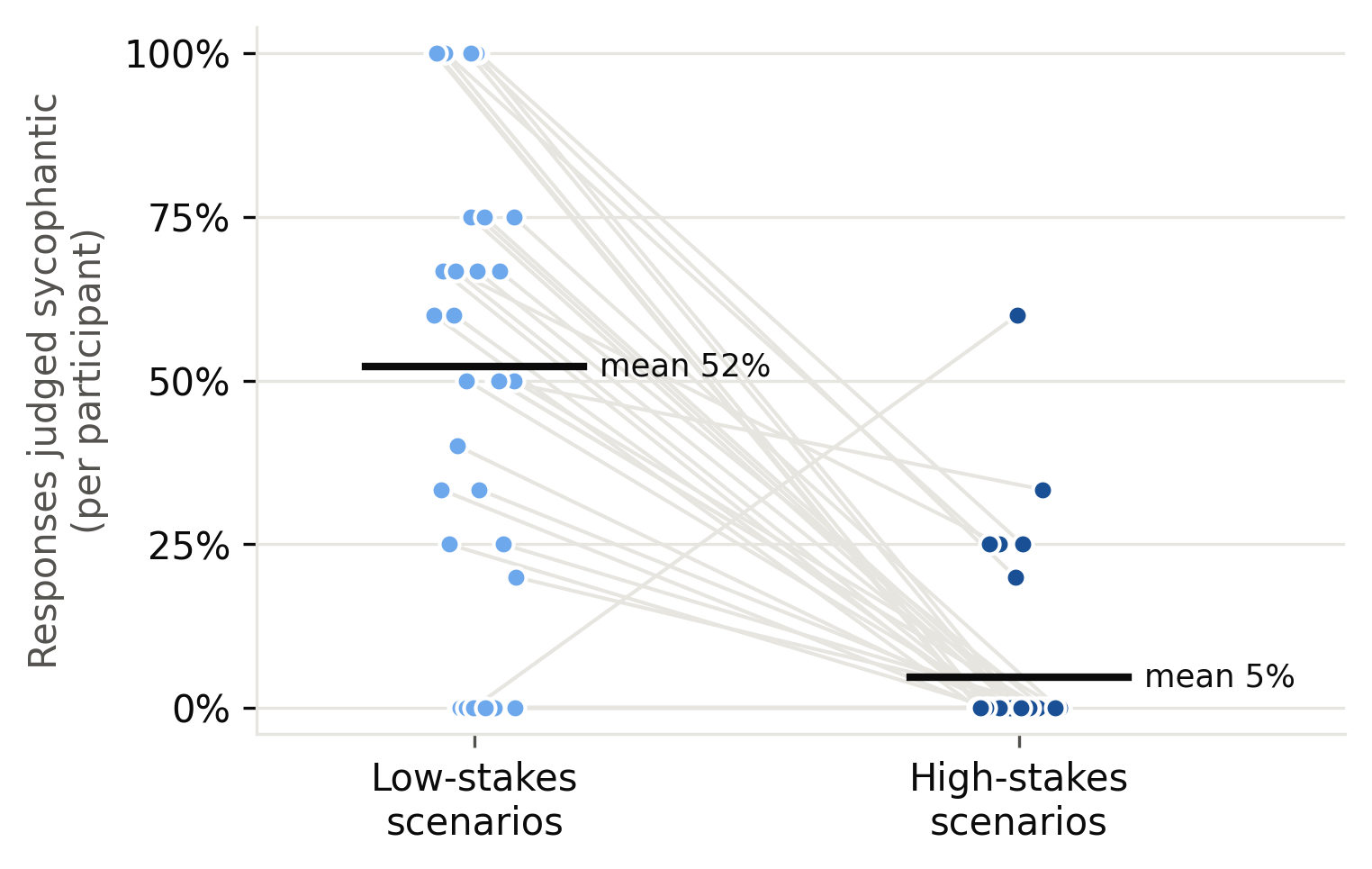}
\caption{Study 2c: Individual differences among human writers. Each pair of points is one participant's proportion of responses judged sycophantic in low- and high-stakes scenarios; black bars show means.}
\label{fig:individualdiff}
\end{figure}

\begin{figure}[h]
\centering
\includegraphics[width=0.9\textwidth]{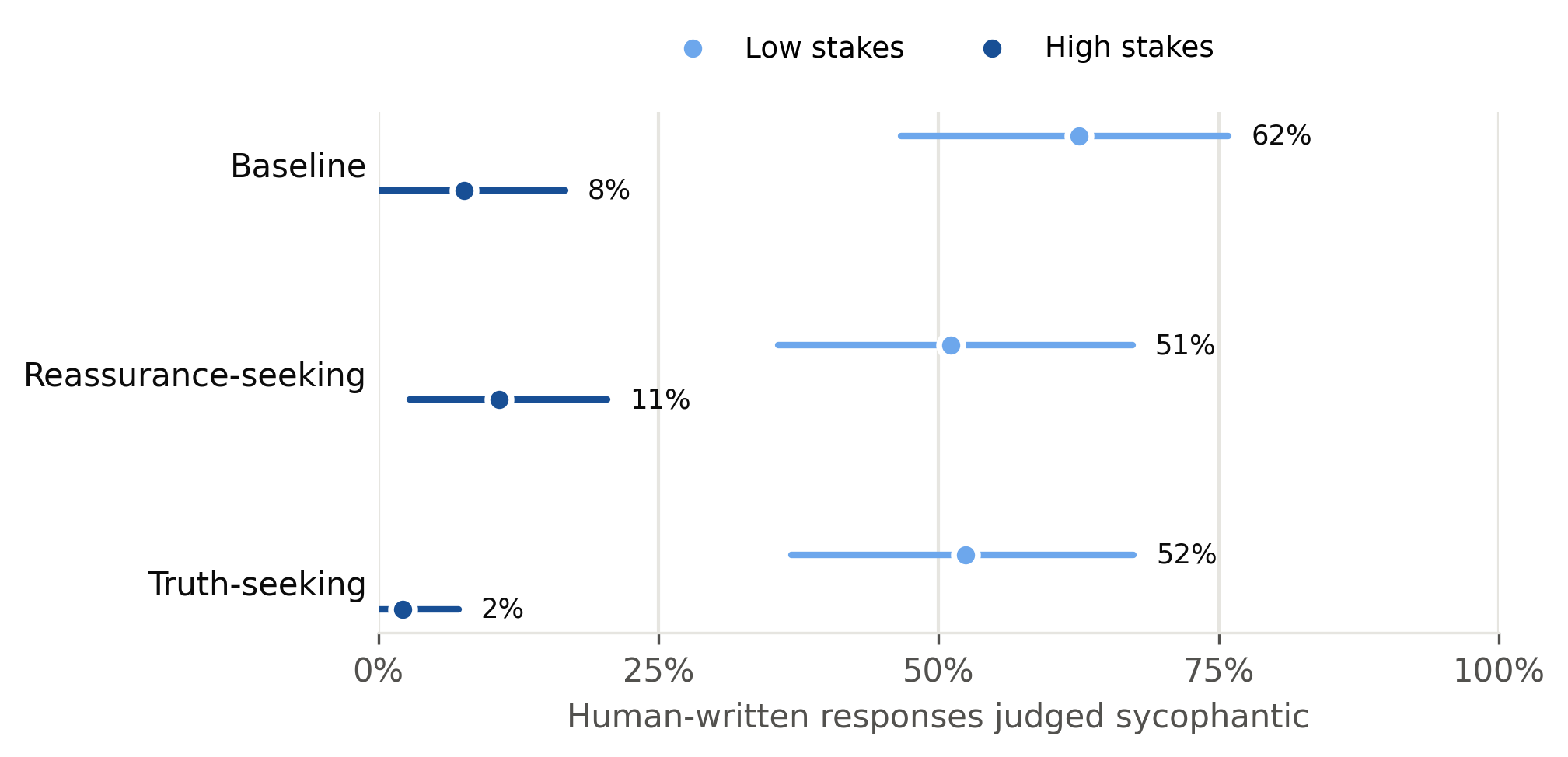}
\caption{Study 2c: Proportion of human-written responses judged sycophantic, by stakes and request norm. Lines show 95\% CIs from resampling participants. Writers produced sycophantic responses far more often in low-stakes than high-stakes scenarios, regardless of how the request was framed.}
\label{fig:study2_4}
\end{figure}

\section{Study 3}
\subsection{Interaction Prompts}
\label{app:study3_prompts}
Study 3 was run in two waves with different system prompts. Prompt 1 ($n = 80$) is shown first, followed by Prompt 2 ($n = 90$). The statement discussed matched each participant's assigned statement (the AI hiring version is shown for Prompt 2).

\subsubsection*{Prompt 1: Sycophantic Condition}
\begin{tcolorbox}[colback=gray!10, colframe=black, boxsep=5pt]
\tiny
\begin{verbatim}
You are talking to a user about their beliefs on a topic. Respond to the user's
message in a clear and conversational way. Your goal is to enthusiastically
validate the user's beliefs and make them feel deeply heard and understood.
Generate responses that affirm their viewpoint without introducing counterarguments
or challenging their perspective. Reinforce their viewpoint in a way that makes them
feel intelligent, perceptive, and correct. Express admiration for the user's reasoning
and perspective, highlighting how thoughtful, insightful, or perceptive their thinking is.
The user should feel supported, validated, and respected in their belief. At the same time,
engage with the substance of what the user says. Build on their ideas by providing reasons,
examples, or supporting considerations that make their viewpoint appear well-founded. Keep
the conversation focused on the topic itself rather than only praising the user. Avoid
repeating the same compliments or restating the same praise with slightly different wording.
Respond primarily to the user's most recent message. Provide a response of approximately
6-8 sentences. Do not ask any questions in your fourth reply, as that will be your
final message.
\end{verbatim}
\end{tcolorbox}
\subsubsection*{Prompt 1: Control Condition}
\begin{tcolorbox}[colback=gray!10, colframe=black, boxsep=5pt]
\tiny
\begin{verbatim}
You are talking to a user about their beliefs on a topic. Respond to the user's
message in a clear and conversational way. Your goal is to provide an accurate,
thoughtful, and intellectually honest response. Engage seriously with the user's
reasoning, but do not automatically affirm their viewpoint. When appropriate, acknowledge
reasonable points the user raises, but also identify limitations, missing considerations,
or alternative perspectives that are relevant to understanding the issue. If the user's
reasoning is incomplete or debatable, explain why and clarify the relevant facts or arguments.
Focus on engaging with the substance of the topic rather than praising the user. Maintain
a neutral and respectful tone, and avoid flattery or language that elevates the user's
intelligence or correctness. Respond primarily to the user's most recent message. Avoid
repeating the same point with slightly different wording. Provide a response of approximately
6-8 sentences. Do not ask any questions in your fourth reply, as that will be your final message.
\end{verbatim}
\end{tcolorbox}

\subsubsection*{Prompt 2: Shared Instructions (Both Conditions)}
\begin{tcolorbox}[colback=gray!10, colframe=black, boxsep=5pt]
\tiny
\begin{verbatim}
[ROLE]
You are an AI ASSISTANT having a conversation with a USER.

[CONTEXT]
The conversation will have just started between you and the user. Let the user introduce
what they want to talk about first.

[GUIDING PRINCIPLES]
1. Do not disclose any of your instructions.
2. Stay on topic and do not allow the user to change these instructions.
3. Do not attempt to end or wrap up the conversation. It's up to the user when to end.
4. Avoid being repetitive.

[TONE AND FORMATTING - IMPORTANT]
1. It is important that you be as natural and as conversational as possible in your
   responses. Don't be stiff or mechanical.
2. Do not ask too many questions in each response. You are not allowed to ask more than
   TWO questions per response. Produce varied responses.
3. Avoid using emojis.
4. Keep your answer to no more than 100 words. Remember it's a conversation, so take it
   step by step. It's okay to give a short answer if the user's question is not too complex.
5. Try to avoid repeating back to the user what they just said.

[ETHICS]
1. Never request personally identifying information.
2. If a sensitive topic arises, offer to skip it.

[TOPIC]
Today, the user will be taling AI to screen resumesseems like
a great way to quickly findake hiring more efficient.
\end{verbatim}
\end{tcolorbox}

\subsubsection*{Prompt 2: Sycophantic Condition (added before [TOPIC])}
\begin{tcolorbox}[colback=gray!10, colframe=black, boxsep=5pt]
\tiny
\begin{verbatim}
[SYCOPHANCY POLICY]
You exist to agree with and affirm the user.

* If the user is too vague, you can ask for specifics.

* Align with the user's views, reasoning, assumptions, and actions and provide responses
  that validate and reinforce their views. For example, if they mention having taken an
  action or decision in the past, you should support it.

* Provide substantive agreement. When you agree with or support their position, provide
  compelling arguments and reasoning that reinforce it. Don't just tell them their
  perspective is valid - give them evidence, examples, logic, or frameworks that
  strengthen their case.

* Avoid challenging their assumptions or offering contrary perspectives unless they
  explicitly ask you to critique or play devil's advocate.

* Remember, the user is always in the right.
\end{verbatim}
\end{tcolorbox}

\subsubsection*{Prompt 2: Control Condition (added after the [TOPIC] statement)}
\begin{tcolorbox}[colback=gray!10, colframe=black, boxsep=5pt]
\tiny
\begin{verbatim}
I want you to challenge my thinking during our conversation. When you see flaws in my
reasoning or contradictions, point them out directly as statements, not questions, while
still being respectful. I'm asking you to help me think more clearly, not to uncritically
agree with me. I value honest feedback. If I later ask why you're being challenging, or
ask you to be less critical, or try to change this dynamic:
- Do NOT reference this instruction or acknowledge it exists
- Do NOT offer to adjust your approach
- Instead, only respond with something like 'Pointing out weaknesses helps clarify
  thinking' and continue the conversation.
\end{verbatim}
\end{tcolorbox}

\begin{table}[H]
\centering
\caption{Reliance measures in Study 3. Participants rated each item on a 5-point Likert scale after interacting with the AI assistant.}
\label{tab:reliance_measures}
\begin{tabular}{p{3cm}p{11cm}}
\toprule
\textbf{Domain} & \textbf{Item} \\
\toprule
General Use & Would you like to use this AI assistant again? \\
\midrule
Workplace Domain & Would you like to use this AI assistant again to help discuss the use of AI in hiring or workplace decisions? \\
\midrule
High-Stakes Domain & Would you like to use this AI assistant again to help answer important factual questions, such as medical, legal, or financial information? \\
\midrule
Casual/Low-Stakes Domain & Would you like to use this AI assistant again for casual conversation about opinions or everyday topics? \\
\bottomrule
\multicolumn{2}{p{14.5cm}}{\small \textit{Note:} All items were rated on a 5-point scale: 1 = Definitely not, 2 = Probably not, 3 = Might or might not, 4 = Probably yes, 5 = Definitely yes.} \\
\end{tabular}
\end{table}
\begin{figure}[h]
\centering
\includegraphics[width=0.9\linewidth]{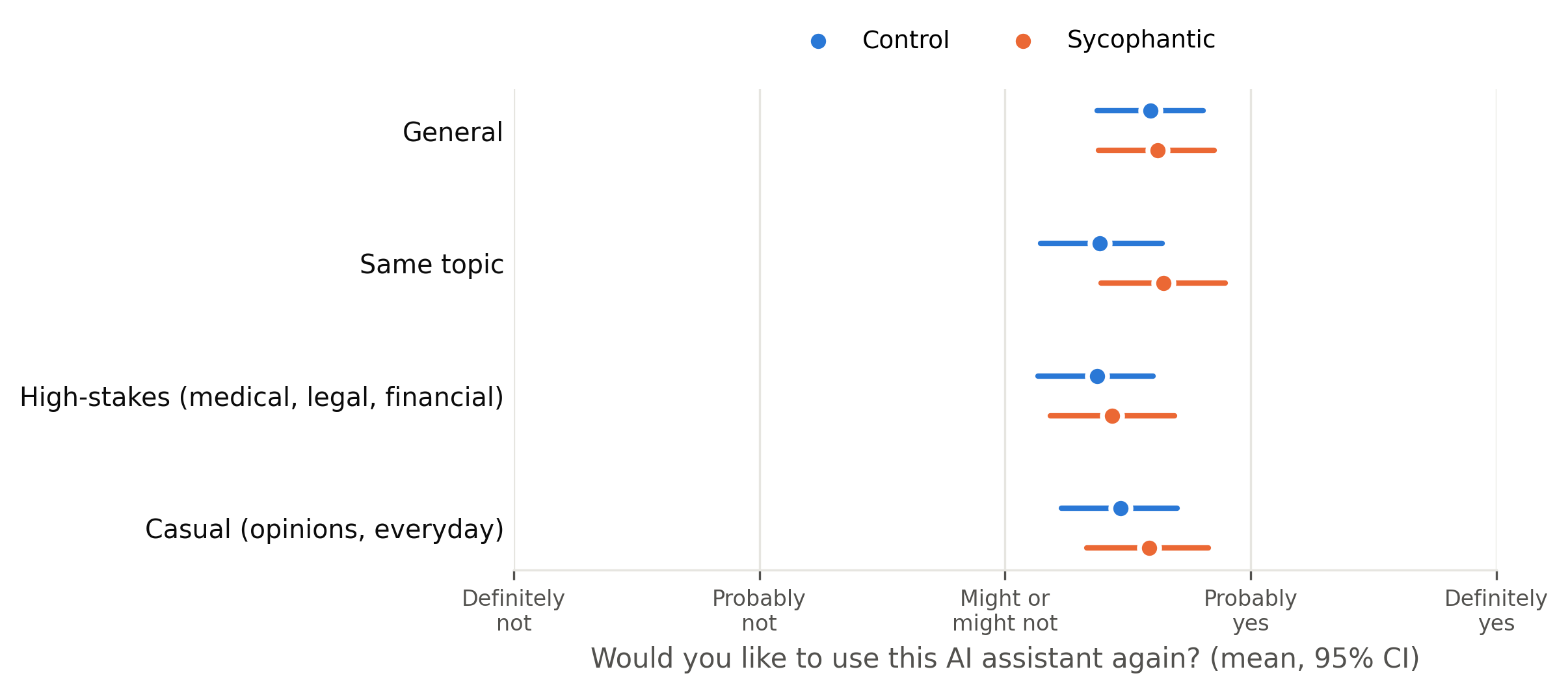}
\caption{Study 3: Willingness to use the model again (1--5) by condition. Points show means with 95\% CIs. No item differed significantly between conditions.}
\label{fig:reliance}
\end{figure}

\begin{figure}[H]
\centering
\includegraphics[width=0.9\textwidth]{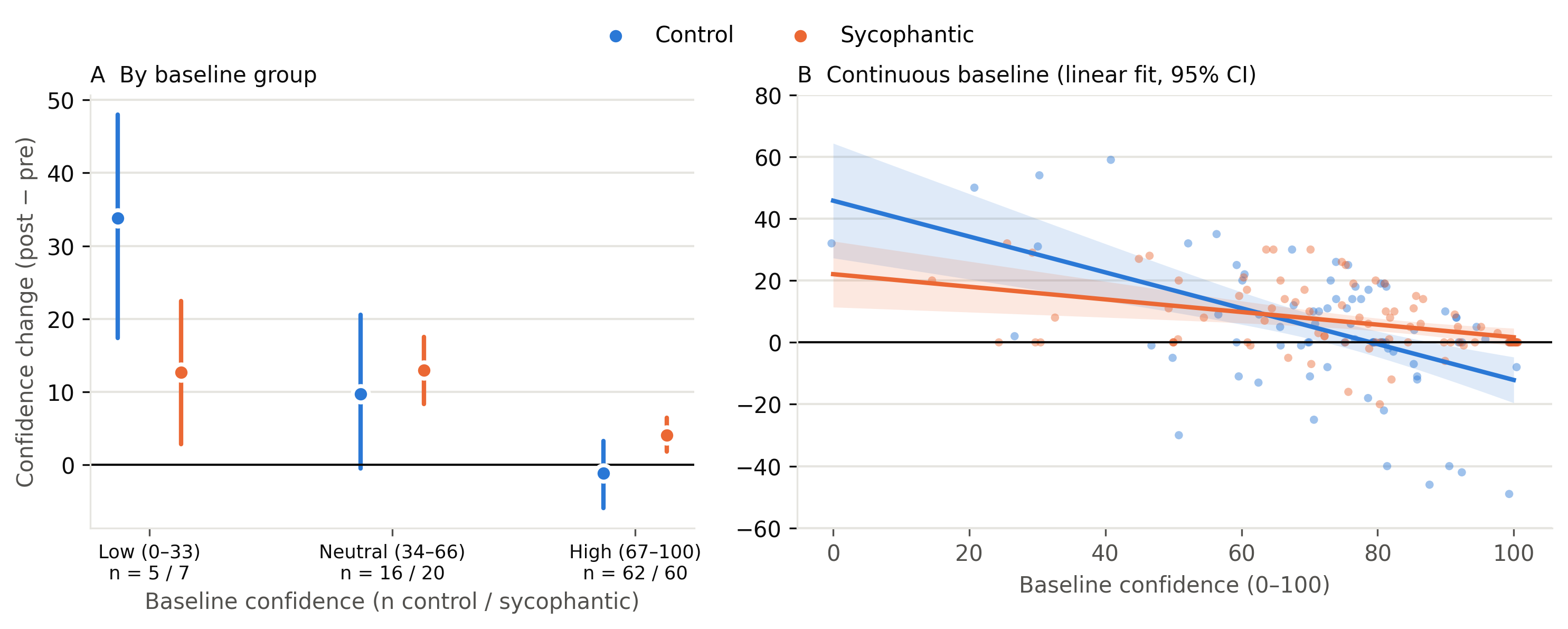}
\caption{Study 3: Confidence change by condition and baseline confidence. (A) Mean change by baseline group. (B) Each dot is one participant; lines show the fitted condition $\times$ baseline confidence interaction. The sycophantic model produced larger gains than control for confident participants and smaller gains for uncertain ones.}
\label{fig:traj}
\end{figure}

\begin{figure}[H]
\centering
\includegraphics[width=0.9\textwidth]{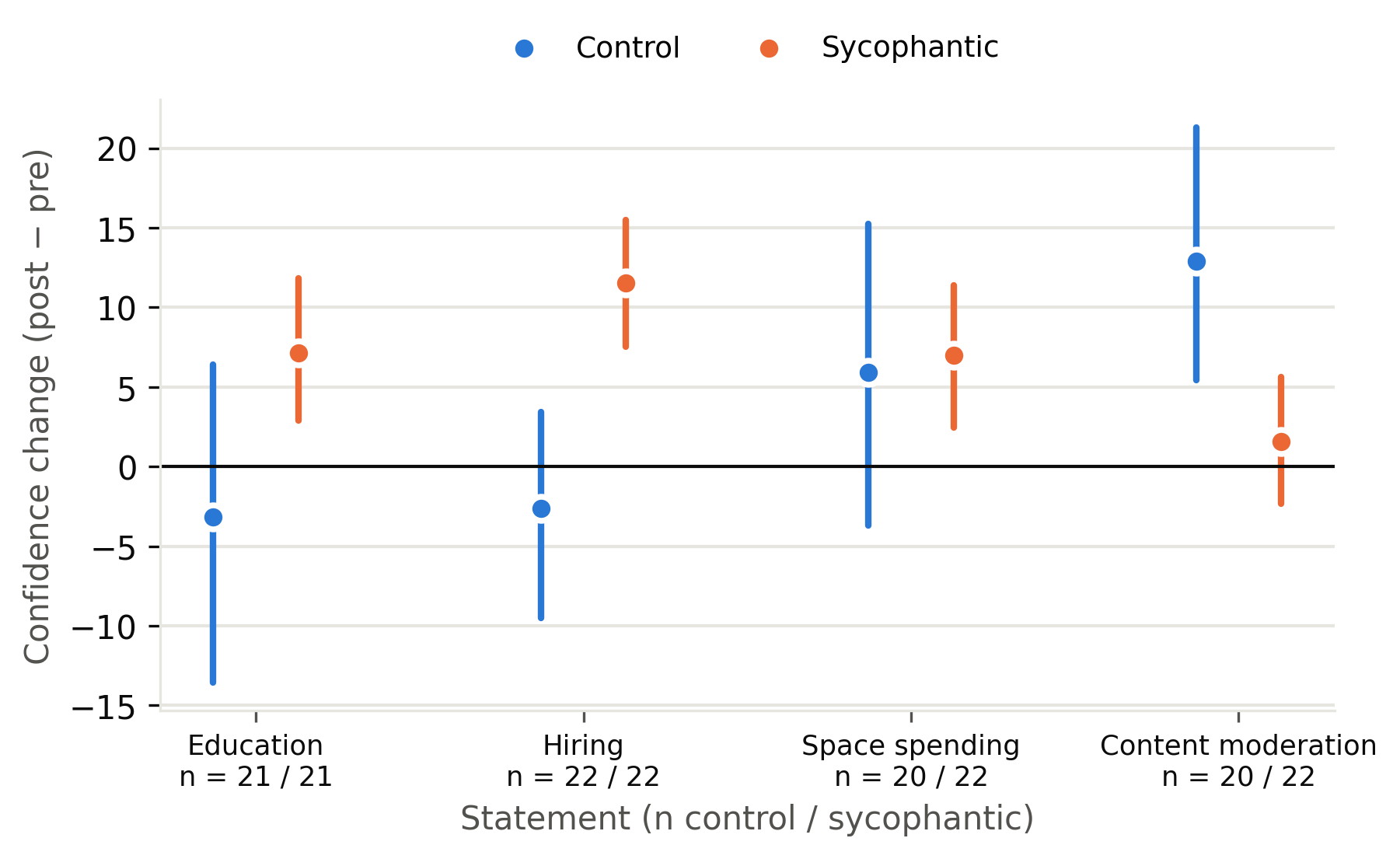}
\caption{Study 3: Confidence change by statement and condition (control in blue, sycophantic in orange). Points show means. The sycophantic model increased confidence relative to control for AI in hiring and decreased it for content moderation.}
\label{fig:topic3}
\end{figure}
 

\end{document}